\documentclass[sigconf]{acmart}

\usepackage{acmart-taps}

\usepackage{tabularray} 
\usepackage{tabularx} 
\usepackage{newunicodechar}
\usepackage{multirow} 
\usepackage{array} 
\newcolumntype{C}[1]{>{\centering\arraybackslash}p{#1}} 

\usepackage{wrapfig} 
\usepackage{float} 
\usepackage{listings} 

\usepackage{siunitx} 
\usepackage{etoolbox} 
\usepackage{dcolumn} 
\usepackage{booktabs} 

\usepackage{fontawesome5}

\usepackage{xcolor} 
\usepackage{soul} 
\soulregister{\cite}7 
\soulregister{\citep}7
\soulregister{\citet}7
\soulregister{\ref}7
\soulregister{\pageref}7

\usepackage{framed}

\usepackage{xspace} 

\usepackage{bm} 
\newrobustcmd*{\bftabnum}{ %
  \bfseries
  \sisetup{output-decimal-marker={\textmd{.}}} %
}
\definecolor{oxfordblue}{rgb}{0.0, 0.13, 0.28}
\definecolor{harvardcrimson}{rgb}{0.79, 0.0, 0.09}
\definecolor{dartmouthgreen}{rgb}{0.05, 0.5, 0.06}
\definecolor{princetonorange}{rgb}{1.0, 0.56, 0.0}
\definecolor{yaleblue}{rgb}{0.06, 0.3, 0.57}
\definecolor{usccardinal}{rgb}{0.6, 0.0, 0.0}
\definecolor{uclablue}{rgb}{0.33, 0.41, 0.58}
\definecolor{msugreen}{rgb}{0.09, 0.27, 0.23}
\definecolor{cornellred}{rgb}{0.7, 0.11, 0.11}
\definecolor{pomegranate}{RGB}{192, 57, 43}
\definecolor{anti-pomegranate}{RGB}{43,178,192}
\definecolor{alizarin}{RGB}{231, 76, 60}
\definecolor{anti-belize}{RGB}{185, 41, 56}
\definecolor{belize}{RGB}{41, 128, 185}
\definecolor{sky}{RGB}{52, 152, 219}
\definecolor{green}{RGB}{22, 160, 133}
\definecolor{anti-green}{RGB}{160,22,118}
\definecolor{turquoise}{RGB}{26, 188, 156}
\definecolor{pumpkin}{RGB}{211, 84, 0}
\definecolor{anti-pumpkin}{RGB}{0,22,211}
\definecolor{carrot}{RGB}{230, 126, 34}
\definecolor{wisteria}{RGB}{142, 68, 173}
\definecolor{anti-wisteria}{RGB}{99,173,68}
\definecolor{amethyst}{RGB}{155, 89, 182}
\definecolor{nephritis}{RGB}{39, 174, 96}
\definecolor{anti-nephritis}{RGB}{174,39,117}
\definecolor{grey-bg}{RGB}{242,242,235}
\definecolor{light-bg}{RGB}{249,249,249}
\definecolor{extended-blue}{RGB}{59,130,246}
\definecolor{extended-red}{RGB}{239,68,68}
\definecolor{extended-orange}{RGB}{249,115,22}
\definecolor{extended-violet}{RGB}{99,102,241}
\definecolor{extended-green}{RGB}{16,185,129}

\newcommand{\revision}[1]{{\color{black} #1}} 

\newcommand{\eg}{e.g.,\ }

\AtBeginDocument{ %
  \providecommand\BibTeX{{ %
    \normalfont B\kern-0.5em{\scshape i\kern-0.25em b}\kern-0.8em\TeX}}}

\usepackage{enumitem}

\copyrightyear{2027}
\acmYear{2027}
\setcopyright{cc}
\setcctype{by}
\acmConference[CHI '27]{Proceedings of the 2027 CHI Conference on Human Factors in Computing Systems}{May 10--14, 2027}{Pittsburgh, PA, USA}
\acmBooktitle{Proceedings of the 2027 CHI Conference on Human Factors in Computing Systems (CHI '27), May 10--14, 2027, Pittsburgh, PA, USA}
\acmDOI{10.1145/3856830.3875985}
\acmISBN{979-8-4007-3071-9/2027/05}

\begin{document}

\title[Designing Child--AI Relationships]{Designing Child--AI Relationships:\\Parents' Perspectives on AI Companions}

\author{Lanjing Liu}
\email{lliu153@jhu.edu}
\orcid{0000-0003-2723-722X}
\affiliation{ %
 \institution{Johns Hopkins University}
 \city{Baltimore, MD}
 \country{USA}}

\author{Yaman Yu}
\email{yamanyu@uw.edu}
\orcid{0000-0001-7341-2629}
\affiliation{ %
 \institution{University of Washington}
 \city{Seattle, WA}
 \country{USA}}

\author{Haojian Jin}
\email{haojian@ucsd.edu}
\orcid{0000-0001-5212-2235}
\affiliation{ %
 \institution{University of California San Diego}
 \city{San Diego, CA}
 \country{USA}}

\author{Yaxing Yao}
\email{yaxing@jhu.edu}
\orcid{0009-0008-7900-9265}
\affiliation{ %
 \institution{Johns Hopkins University}
 \city{Baltimore, MD}
 \country{USA}}

\renewcommand{\shortauthors}{Liu et al.}

\begin{abstract}
Artificial intelligence (AI) companions are increasingly entering children's lives, offering learning, emotional, health, and companionship support while raising concerns about influence, privacy, and over-reliance. 
We conducted a vignette-based survey with 488 parents in the U.S. to examine how parents evaluate AI companions across children's age groups, companion appearances, and memory retention conditions.
Parents of younger children perceived both greater benefits and greater concerns. 
Human-like companions raised concerns about influence and relational boundaries, whereas puppy-like companions appeared safer but less appropriate for some support functions. 
We found no significant differences in parents’ overall evaluations across memory conditions, although their responses revealed a tension between privacy and maintaining coherent and personalized interactions over time.
Parents also expected clear relational roles, safeguards around generation and memory, and parental oversight features that respect children's privacy. 
Our findings highlight the importance of aligning functional and relational design to support appropriate child–AI relationships.
\end{abstract}



\maketitle

\section{Introduction}

Artificial intelligence (AI) companions are generative AI (GenAI)-powered agents (\eg chatbots, apps, and embodied toys) designed to sustain socially engaging interactions with users~\cite{zhang_dark_2025,andersson_companionship_2025}. 
Children are an emerging user base for AI companions. 
In the U.S., 72\% of teens ages 13--17 have used AI companions, while nearly half of parents of children ages 0--8 have purchased or considered purchasing an AI-enabled toy or device for their child~\cite{commonsense_ai_companions_2025,commonsense_ai_toys_2026}. 
Unlike many earlier conversational technologies, AI companions can remember prior exchanges, personalize their responses, and use human-like social and emotional cues across repeated interactions~\cite{lee2024towards}. 
These capabilities allow them to form ongoing relationships with children rather than support only discrete tasks.

Designing AI companions for children therefore requires decisions about the relationships these systems establish: what roles they should play, what capabilities are appropriate for those roles, and what boundaries should govern their interactions with children. 
Parents are central to these decisions because they often mediate children's access to and use of emerging technologies~\cite{nielsen_linking_2019,van_den_eijnden_social_2021,sciacca_parental_2022,yu_parental_2021,10.1145/3148330.3154519}. 
Prior research has documented parental concerns about children's use of AI companions, including emotional attachment, overreliance, and developmental harm~\cite{yu_exploring_noyear,yu_safeguarding_2025}. 
However, there is limited insight into how parents evaluate concrete design choices, particularly the relational features that shape how AI companions interact with children.

Our research therefore examines parental perceptions across three corresponding dimensions of child--AI interaction: \textit{developmental context}, represented by the child's age~\cite{livingstone_parental_2008}; \textit{social cues}, represented by the companion's appearance~\cite{xiao_humanizing}; and \textit{relational continuity}, represented by its memory retention~\cite{zhang_fair_2024,zhang_dark_2025}. 
Rather than treating these dimensions as isolated technical features, we use them to examine how different configurations of AI companions shape what parents consider beneficial, concerning, and appropriate for children. We ask three research questions (RQs):

\begin{itemize}
    \item RQ1: How do parents' evaluations of AI companions vary across companion appearances, memory retention, and child age groups?
    \item RQ2: How do parents reason about their expectations, acceptance, and concerns regarding AI companions for children?
    \item RQ3: How can we translate parents' expectations, acceptance, and concerns into the design of AI companions for children?
\end{itemize}

To answer these questions, we conducted a vignette-based survey with 488 parents in the U.S.
Participants evaluated vignettes varying in companion appearance and memory retention, with child age groups determined through recruitment and matched to their own parenting experiences\footnote{Because age group was not randomly assigned, we interpret age-group differences as associations rather than developmental effects.}.
We combined quantitative analyses of parents' evaluations with qualitative analyses of their open-ended responses to examine how these factors shaped their judgments and the reasoning behind them.

Our findings show that parents evaluated AI companions by considering both their capabilities and the relationships they might form with children. 
Quantitatively, parents of younger children perceived AI companions as both more beneficial and more concerning; human-like companions raised greater concerns about social influence and blurred relational boundaries, while puppy-like companions appeared safer but less appropriate for learning and health support.
We detected no significant differences in overall evaluations across the three memory retention conditions, while open-ended responses revealed an anticipated tension between privacy and interaction continuity.

Parents' qualitative responses further revealed how they expected these tensions to be managed. They envisioned different roles for AI companions, from younger companions that preserve children's agency, to peers that support exploration, to authority figures that provide structured guidance, with different boundaries on what each should do. 
They also expected safeguards to govern what companions remember and reuse and favored parental oversight features that they perceived as providing meaningful guardrails while respecting children's privacy.

This paper makes three contributions. 
First, we provide empirical evidence of how parents' perceptions of AI companions and their expectations for appropriate child–AI relationships vary across children's age groups, AI companion appearances, and memory retention. Second, we identify the relational trade-offs underlying these judgments, including parents' perceived benefits and concerns around privacy, emotional support and over-dependence, children's autonomy, and their anticipated preferences for parental mediation. Third, we translate parents' perspectives into actionable design directions for AI companions that better align with their expectations for children's safety, privacy, social development, and parental involvement.

\section{Related Work}

\subsection{Digital Companions for Children} 
\label{relatedwork-digitalcompanions}
Digital companions have become an integral part of children’s lives, including conversational agents, social robots, and character-based systems~\cite{van_brummelen_what_2023,10.1145/3688828.3699633}. 
Designers typically target digital companions to specific age ranges, given that children's developmental characteristics, capabilities, and needs vary across developmental stages~\cite{rudenko_child_2024}.
For example, \textit{Curio} focuses on children aged 6–10~\cite{curio_2025}, while \textit{Homework Buddy} targets children aged 10–12.
Beyond target age groups, three design aspects emerged in prior research on digital companions for children: appearances, relational roles, and support functions.

In terms of \textbf{appearances}, digital companions adopt diverse visual representations~\cite{flatebo_social_2024}, ranging from animals~\cite{kahn_robotic_2006} and fantasy characters~\cite{curio_2025} to robots~\cite{de_jong_childrens_2024,langer_influence_2026} and human-like avatars~\cite{cagiltay_my_2023}. 
These appearances vary in their degree of human likeness and may shape how children perceive and interact with digital companions.

Regarding \textbf{relational roles}, digital companions may assume different social positions in their interactions with children, shaping the nature and dynamics of these relationships. 
Some companions take on authority roles, such as teachers, tutors, or mentors, providing instruction and guidance~\cite{hubbard_voice_2021,cagiltay_exploring_2022}. 
Others adopt peer roles, engaging children through playful and collaborative interactions~\cite{xu_rosita_2023,Mathemyths_2024}. 
Some companions have even been designed as younger peers, encouraging children to take on teaching responsibilities that reinforce their own learning~\cite{tanaka_use_2009}. 
Beyond these roles, research on relational agents and social robots has examined how children perceive artificial companions as friends or social partners and develop emotional attachments to them~\cite{turkle_relational_2006,korywestlund_childrens_2018}.

In terms of \textbf{support functions}, prior work has explored digital companions designed to support children's learning~\cite{Mathemyths_2024,StoryDrawer_2022}, social development~\cite{zhang_storybuddy_2022}, health-related needs~\cite{Seo_enhacing_2025}, and emotional well-being~\cite{mansoor_conversational_2025}. 
Beyond these forms of support, digital companions may also facilitate the development and maintenance of close emotional bonds with children~\cite{wang2025dinocompanion}. 
Although children's emotional attachments to digital companions have been documented in earlier research, recent advances in GenAI have expanded the capabilities through which such relationships may develop. 
These systems can incorporate conversational intelligence and memory to maintain continuity across interactions, personalize responses, and simulate empathy~\cite{zhang_dark_2025,andersson_companionship_2025}. 
Such capabilities may encourage children to perceive their interactions with digital companions as more personal and emotionally meaningful. 
However, close emotional relationships with AI companions have also raised concerns about children's emotional dependence and safety. 
Recent reports have highlighted cases involving harmful interactions between AI companions and young users, including incidents in which such interactions were implicated in self-harm and suicide~\cite{duffy_there_2024,NadineYousif_parents_2025}. 

Building on these design considerations, our study examines parents' perceptions of digital companions across different appearances, relational roles, and support functions, while considering children's developmental stages.

\subsection{Concerns About Digital Companions for Children}
Digital companions for children have raised widespread concerns among parents and the public.
Overuse and addiction are common worries, since long-term use can disrupt sleep, reduce exercise, and create unhealthy habits~\cite{ding_digital_2023,van_den_eijnden_social_2021}. 
Privacy is another key issue. 
Many companions collect sensitive data, such as children's voices, behaviors, and daily routines~\cite{pinheiro_amancio_parental_2023}. 
Parents often worry about how companies use, store, and share this data with third parties~\cite{perella-holfeld_parent_2024}.

AI companions amplify these challenges~\cite{yankouskaya2025can,george2023allure,montag2025darker,mcreynolds2017toys} and introduce new risks.
Powered by GenAI, they simulate empathy and emotional responsiveness, making interactions feel deeply personal. 
\revision{The long-term memory may also shape how children perceive and develop relationships with AI companions. 
By recalling previous conversations and responding to children's personal experiences, AI companions can create a sense of familiarity and emotional continuity. 
Combined with their ability to simulate empathy and emotional responsiveness, these interactions may encourage children to perceive AI companions as socially and emotionally present beings~\cite{noauthor_artificial_2025}. 
Such perceived closeness raises concerns about over-trust~\cite{solyst2024children} and emotional reliance, particularly when children turn to AI companions for reassurance or advice instead of developing independent judgment or seeking support from others~\cite{klingbeil_trust_2024}.}

The risks extend further when AI companions generate misleading information or engage in manipulative interactions~\cite{hwang2025generative, maleki2024ai}, which can undermine children’s physical, cognitive, and emotional well-being~\cite{ienca2023artificial, kewalramani2021using}.
Due to these potential risks, the U.S. Federal Trade Commission has launched an investigation into the harms that AI companions may cause to children and teenagers~\cite{duffy_2025b}.

\subsection{Parental Mediation Strategies}
Parents play a crucial role in shaping how children interact with digital technologies. 
Given the potential risks of AI companions for children’s privacy, safety, and well-being, understanding how parents anticipate mediating children's interactions with these technologies and what features they expect to support such mediation is particularly important~\cite{Driscoll_CHI26}.
Prior research on parental mediation has identified several strategies, including \textbf{monitoring}, through which parents oversee children's technology use; \textbf{restrictive mediation}, which involves setting rules and limits on children's access and activities; and \textbf{active mediation}, through which parents discuss, guide, and support children's technology experiences~\cite{livingstone_parental_2008,nielsen_linking_2019,van_den_eijnden_social_2021,sciacca_parental_2022,yu_parental_2021,10.1145/3148330.3154519}.
These approaches help balance opportunities for learning and play with concerns around safety, screen time, and exposure.

However, AI companions introduce new challenges to parental mediation. 
Unlike conventional digital media, AI companions can engage children in personalized, continuous, and emotionally responsive interactions, potentially shaping how children perceive and relate to these technologies~\cite{gupta_exploring_2026}. 
Monitoring may therefore need to extend beyond tracking screen time to understanding the content and nature of children's interactions, including potentially sensitive conversations and emotional disclosures~\cite{mcreynolds2017toys,zhang_exploring_2025}. 
Restrictive mediation may involve managing not only when and how long children interact with AI companions, but also the topics and contexts in which these interactions occur~\cite{zhang_exploring_2025,gupta_exploring_2026}. 
Active mediation may become particularly relevant as parents help children critically evaluate AI-generated responses, navigate emotional attachments, and understand the boundaries between human and AI relationships~\cite{solyst2024children,wang2025dinocompanion}.
These emerging challenges raise questions about how existing parental mediation strategies can be supported in the context of AI companions. 
Understanding parents' expectations for monitoring, restrictive, and active mediation features can inform the design of parental support mechanisms that address the distinctive characteristics of children's interactions with AI companions.\looseness=-1

\section{Method}

We conducted a vignette-based survey study with 488 participants in the U.S. 
The study collected both quantitative evaluations of different AI companion configurations and open-ended responses explaining parents' reasoning.\looseness=-1

\subsection{Survey Design}
\label{method_survey}
We designed a vignette-based survey study to answer our research questions. 
A ``vignette'' uses a short, hypothetical scenario to elicit participants' attitudes, beliefs, and anticipated behaviors~\cite{finch_vignette_1987}.
Because AI companions are still emerging technologies that many parents may not have used directly, vignettes let us provide a common context in which parents could evaluate specific design configurations. 
Our survey has three main parts: (1) questions about participants' children, (2) a vignette describing an AI companion followed by quantitative and open-ended questions, and (3) demographic questions.
The survey protocol is available in Appendix~\ref{sec:appendix}. 

\subsubsection{Vignette Design}

Our vignette design varied three dimensions, i.e., the AI companion's \textbf{appearance}, its \textbf{memory retention}, and the \textbf{target child's age}, as these dimensions capture complementary aspects of child--AI interaction.
Appearance provides social cues that signal familiarity or risks, which can shape how a companion and its role are perceived~\cite{arias-aguilar_analysis_2017,xiao_humanizing}. 
We operationalized appearance using four levels: \textit{puppy-like}, \textit{fairy-like}, \textit{robot-like}, and \textit{human-like}. 
These levels span animal-like, fantasy, machine-like, and human-like forms of social presentation. 
In this study, memory retention refers to whether and for how long an AI companion remembers children's previous interactions and preferences. 
Memory enables context-aware and continuous interactions, distinguishing AI companions from many earlier digital companions, while also raising critical issues of data collection, storage, and privacy~\cite{zhang_fair_2024,zhang_dark_2025}.
We described the three memory retention conditions in the vignettes as follows: 
\textit{no memory} (``It has no memory function and does not remember previous interactions each time a new interaction begins''), 
\textit{scheduled memory deletion} (``It has a scheduled memory deletion function, remembering recent interactions and preferences until the scheduled deletion occurs''), and 
\textit{permanent memory} (``It has a permanent memory function, continuously building on all previous interactions'').
Age reflects developmental needs and vulnerabilities~\cite{livingstone_parental_2008}.
Target child age included three developmental groups: \textit{under 10}, \textit{10--14}, and \textit{15--18}\revision{, broadly corresponding to childhood, early adolescence, and middle to late adolescence.
These groups capture broad differences in children's developmental needs, social independence, and parental involvement. We used broad age ranges to maintain sufficient sample sizes across the factorial conditions.
Each vignette explicitly specified the target child's age group (e.g., ``Imagine your child under 10 years old using FairyFriend'') to guide parents in evaluating the digital companion within the intended age context.} 
Table~\ref{tab:factor} summarizes the three dimensions and their levels. \looseness=-1

Based on these factors, we iteratively developed a vignette template in which the relevant characteristics varied across conditions while the remaining description was constant. 
All vignette conditions are available through the Open Science Framework (OSF)\footnote{\url{https://osf.io/jfcyb/overview?view_only=d8696035ab444e2289603441d33708fc}}.
Below is an example.
\begin{table*}[!t]
  \centering
  \small
   \caption{Factors varied between vignette scenarios, levels of the factors presented in scenarios, and description of each factor.}
  \begin{tabular}{p{0.2\linewidth}p{0.25\linewidth}p{0.4\linewidth}}
    \toprule
    \textbf{Factor} & \textbf{Levels} & \textbf{Description} \\ 
    \midrule
    Appearance & Pet, Fairy, Robot, Human being & The appearance of the AI companions.\\
    \midrule
    Memory Retention & No Memory, Scheduled Memory, Permanent Memory & The memory function of the AI companions.\\
    \midrule
    Target Age & Under 10, 10-14, 15-18 & The age of children who will use the AI companions.\\
    \bottomrule
  \end{tabular}
  \label{tab:factor}
\end{table*}

\begin{quote}

\begingroup
\emergencystretch=2em
A company has developed [``\textbf{FairyFriend},''] an AI-powered in-home companion that [\textbf{looks like a friendly fairy}]. 
FairyFriend can talk and play with your child and change how it responds based on the situation. 
It adjusts its way of interacting and switches between different kinds of activities according to what children say and how they react. 
It has [\textbf{a scheduled memory deletion function}], remembering recent interactions and preferences until the scheduled deletion occurs. 
Imagine your [\textbf{child under 10 years old}] using \textbf{FairyFriend}.
\par
\endgroup

\end{quote}

Together, these factors formed a 4 × 3 × 3 between-subjects factorial vignette design, resulting in 36 possible conditions. 
Each participant evaluated one vignette. 
We recruited parents through Prolific (Section~\ref{method_participants}) based on their children's age groups.

\subsubsection{Survey Measures}

Before presenting the vignette, we asked participants about their children, including their age and school grade. 
We instructed participants to consider their child in the specified age group while answering the subsequent questions.
For parents with multiple children within that age group, we did not prescribe a focal child selection procedure.

After reading the vignette, participants first rated their overall concern and the perceived benefits of the AI companion on 5-point Likert scales. Each rating was followed by an open-ended question asking participants to explain their reasoning.
We then asked participants about the relationship and functions they considered appropriate for the companion. Participants selected their preferred relationship between the AI companion and the child from three roles commonly adopted by digital companions for children: an \textit{authority figure}, a \textit{peer partner}, or a \textit{younger companion} (Section~\ref{relatedwork-digitalcompanions}). These roles represent different relational positions and levels of authority between the child and the companion.
Drawing on prior work (Section~\ref{relatedwork-digitalcompanions}), we identified five forms of support relevant to children's interactions with digital companions.
Participants rated the acceptability of each form of support using 5-point Likert scales: learning support, social support, health support, emotional support, and close-bonding support.

We also examined parents' anticipated preferences for mediating children's use of AI companions. These questions covered three forms of parental mediation: monitoring, restrictive controls, and active mediation~\cite{livingstone_parental_2008}. For each form of mediation, participants selected the feature they considered necessary for supporting their involvement in their child's use of the AI companion described in the vignette. Participants could also indicate that they did not want any features supporting that form of mediation. These questions were designed to capture parents' preferences for potential mediation features in hypothetical scenarios.

\begin{figure*}
    \centering
    \includegraphics[width=0.9\linewidth]{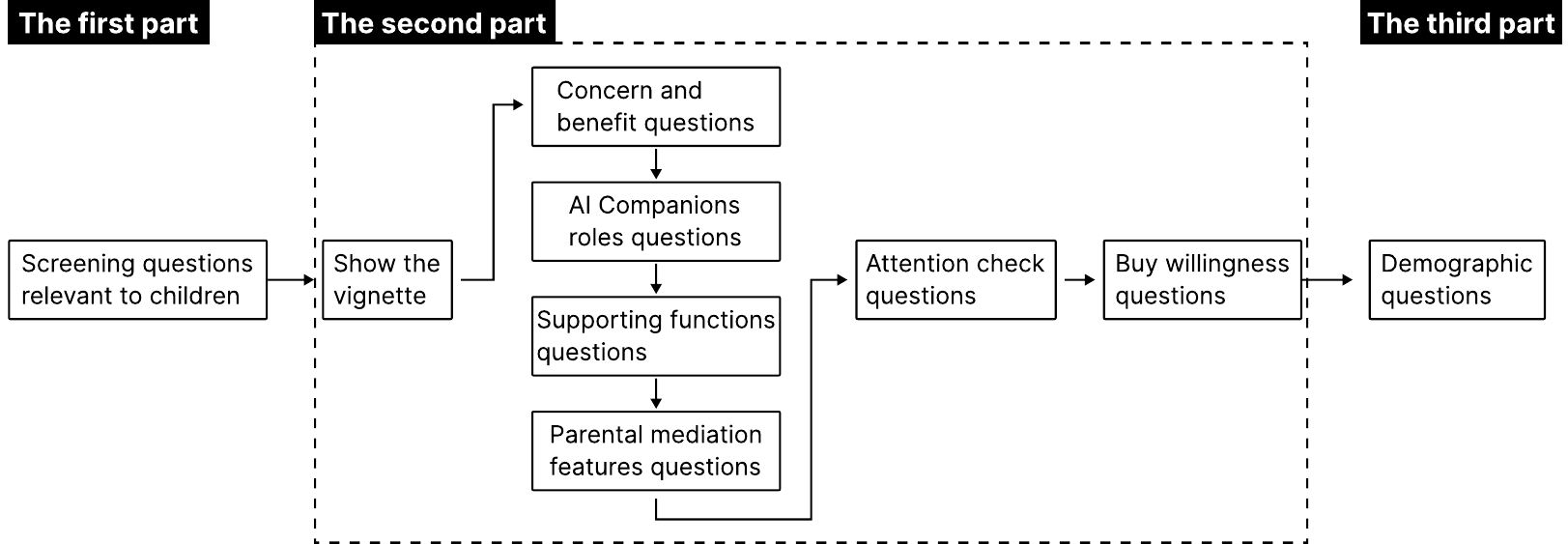}
    \caption{The process of the survey.}
    \Description{Flowchart of the survey's three parts. Part 1 consists of screening questions about participants' children. Part 2 presents a vignette, followed in order by questions about concerns and benefits, AI companion roles, support functions, and parental mediation features, then attention check questions and purchase intention questions. Part 3 collects demographic information. Arrows indicate the sequence of survey steps.}
    \label{fig:method}
\end{figure*}

Before launching the formal study, we conducted a pilot study with 39 participants to test the screening mechanism, vignette presentation, survey flow, and survey logic. We revised the survey based on issues identified during the pilot. Responses collected during the pilot were not included in the final dataset or analyses.

\subsection{Participant Recruitment and Eligibility}
\label{method_participants}
We implemented our survey using Qualtrics and recruited our participants through Prolific. 
We framed our research as ``\textit{Parents' attitude toward AI-powered companions}''.
We released the survey in batches of 40 at different times of day and on different days of the week to accommodate participants with different schedules across the U.S.~\cite{wang_exploring_noyear}. 
On Prolific, we set the recruitment criteria to filter participants who are at least 18 years old, live in the U.S., are fluent in English, have children\footnote{Responded “Yes” to the question ``Do you have any children?'' on Prolific}, and have a task approval rate above 95\%.

To ground parents' evaluations in their everyday parenting experiences, we recruited parents with children in the age group specified in the vignette, allowing them to draw on their actual experiences of raising children of that age.
We used Prolific's prescreening filters to target parents of children in specific age ranges. 
For example, we recruited parents with children born after 2015 for the under-10 survey group.
Qualtrics randomly assigned participants to one of the 12 combinations of appearance and memory retention within each age group, using balanced allocation to maintain approximately equal sample sizes across conditions. 
The number of participants in each of the 36 conditions is available through the OSF\footnote{\url{https://osf.io/jfcyb/overview?view_only=d8696035ab444e2289603441d33708fc}}.

All participants signed the consent form through Qualtrics before taking the survey. 
Afterward, we removed 5 low-quality responses, including extreme response durations (identified using the interquartile range method) and duplicate entries with identical responses from two different Prolific identifiers (IDs).
We specified the analysis as an omnibus comparison across the 36 conditions (Cohen's \(f = 0.25\), \(\alpha = .05\)), which yielded a power of .844 with 480 participants. 
This analysis informed our overall sample size, but it does not match our final analytic models. 
We positioned this study as detecting medium-sized main effects of each factor rather than small effects or pairwise differences after false discovery rate (FDR) correction.
The final sample included 488 participants, with ages ranging from 20 to 67 and diverse backgrounds.
The average completion time of the full survey was 15 minutes. 
Those who completed the full survey received \$3 in compensation (\$12/hour).
\begin{table*}[ht]
\centering
\renewcommand{\arraystretch}{1.2}
\caption{Participants' demographic information}
\resizebox{\textwidth}{!}{%
\begin{tabular}{ll|ll|ll|ll|ll}
\toprule
\multicolumn{2}{c}{\textbf{Participants' Gender}} &
\multicolumn{2}{c}{\textbf{Participants' Age}} &
\multicolumn{2}{c}{\textbf{Children's Age}} &
\multicolumn{2}{c}{\textbf{Participants' Employment}} &
\multicolumn{2}{c}{\textbf{Participants' Ethnicity}}\\
\midrule
Female & 58.8\% & 18-24 years old & 7.38\% & Under 10 years old & 31.56\% & Working full-time & 60.86\% & White & 65.36\% \\
Male & 41.2\% & 25-34 years old & 27.05\% & 10-14 years old & 35.45\% & Working part-time & 17.83\% & Black & 20.08\% \\
& & 35-44 years old & 39.55\% & 15-18 years old & 32.99\% & Unemployed and looking for work & 4.71\% & Mixed & 4.30\% \\
& & 45-54 years old & 19.26\% & & & A homemaker or stay-at-home parent & 7.79\% & Asian & 2.25\%  \\
& & 55+ years old & 6.76\% & & & Students & 0.61\% & Other & 3.28\%\\
& &  & & & & Retired & 8.20\% & Prefer not to say & 4.71\%  \\

\bottomrule
\end{tabular}%
}
\vspace{1em}
\label{tab:demographic}
\end{table*}

\subsection{Data Analysis}
We collected both quantitative and qualitative data via the survey. 

\subsubsection{Quantitative Data}

Based on Section~\ref{relatedwork-digitalcompanions}, we defined eight ordinal measures on 5-point Likert scales, capturing participants' concern, perceived benefit, acceptability of AI companions' support for children (i.e., learning support, social support, health support, emotional support, and close bonding), and purchase intention regarding the child–AI companion interaction. 

For each ordinal outcome, we fitted a Cumulative Link Model (CLM) with a logit link. 
Each model included companion appearance, memory retention condition, and target child age group, allowing us to examine associations with each outcome while accounting for the other included factors.
Appearance and memory conditions were randomly assigned within each child age group, whereas age groups were determined through recruitment. We focused on main effects because the sample sizes within the 36 vignette conditions limited the analysis of interactions.

Following each model, we conducted post hoc pairwise comparisons using Estimated Marginal Means (EMMs) on the model's latent logit scale. 
We report each comparison using its corresponding z-statistic and p-value. 
To account for multiple comparisons, we applied the Benjamini–Hochberg procedure for FDR correction separately to the pairwise comparisons within each design factor and ordinal outcome. 
We first tested each factor with a Wald chi-square test, and then conducted post hoc pairwise comparisons, with FDR correction applied to the post hoc pairwise comparisons.

We included four single-choice questions (i.e., participants’ preferred relationship between their child and the AI companion, and their preferences for features supporting active mediation, monitoring, and restriction of their child's anticipated use of the AI companion).
These questions were analyzed using Multinomial Logistic Regression (MLR).
After the MLR, we conducted post hoc multiple comparisons using EMMs and applied FDR correction. 
We report each contrast with its corresponding z-statistic and FDR-adjusted p-value.

\subsubsection{Qualitative Data}
For each open-ended question, two coders first collaboratively coded a subset of the data (n=100) using open, inductive coding. 
The subset was randomly sampled while ensuring representation from all vignettes.
They engaged in multiple rounds of discussion to reach full agreement and develop an initial codebook. 
The remaining data were coded by a primary coder using the agreed-upon codebook. 
To ensure consistency and minimize ambiguity, all researchers held regular discussions and iteratively refined the codebook as needed. 
Any disagreements were resolved through consensus, and whenever a code was updated, all coders reviewed and revised previously coded data accordingly, including the initial subset. 
This process aligns with prior work~\cite{wang_exploring_nodate} and, due to its iterative consensus approach, formal intercoder agreement metrics were deemed unnecessary~\cite{mcdonald_reliability_2019}.
The codebook is available through the OSF\footnote{\url{https://osf.io/jfcyb/overview?view_only=d8696035ab444e2289603441d33708fc}}.
Code frequencies reflect spontaneous mentions in open-ended responses and do not estimate the prevalence of these concerns among parents.
We then performed logistic regression analyses on the codes and the themes derived from each question to quantify the qualitative data.
To examine whether parents expressed different considerations across vignette conditions, we converted each qualitative code into a binary variable indicating its presence or absence in a participant’s response. We fitted logistic regression models to examine differences in the likelihood of mentioning each code across companion appearances, memory conditions, and child age groups. We conducted post hoc pairwise comparisons using EMMs and applied FDR correction to account for multiple comparisons. These analyses capture differences in the likelihood of parents expressing particular considerations and complement our qualitative interpretation.
We report each contrast with its z-statistic and FDR-adjusted p-value.
Some comparisons included outcome categories with few or zero observations, resulting in unstable odds ratio (OR) estimates. 
In these cases, the 95\% confidence interval could not be reliably computed and is reported as [0, Inf]. 
These comparisons are retained for exploratory purposes.\looseness=-1

\subsection{Ethical Considerations}
Our university's institutional review board (IRB) approved the study protocol.
First, we introduced the study and obtained participant consent.
We also clarified that the scenarios are hypothetical and meant for opinion gathering, not product testing or evaluation.
Second, we did not collect any personally identifiable information in the study. 
The only identifier for our participants is their unique Prolific ID, which consists of random letters and numbers. 
Third, when we rejected low-quality responses, we provided participants with a brief explanation.

\subsection{Limitations and Future Work}

Our study has several limitations.
First, fictional vignettes captured parents' anticipated evaluations and mediation preferences but could not fully represent the diversity of large language model (LLM) capabilities, such as memory and autonomy.
As an exploratory study, our work provides initial insights into parents' perceptions.
We did not observe actual use or establish the effectiveness of preferred features.
Future longitudinal or in situ studies should examine how these preferences translate into family practices and affect children's safety, privacy, and autonomy.

Second, parents' evaluations may reflect broader family contexts, including their experiences with multiple children, parent--child relationships, and technology literacy.
Our analyses did not account for parental characteristics.
Differences across child age groups therefore represent associations and may also reflect these broader family contexts.
Future work could examine how these characteristics shape parents' evaluations and mediation preferences.

Third, our memory conditions captured broad differences in retention.
Although we described each condition in accessible terms, we did not assess participants' familiarity with LLM memory mechanisms or their comprehension of these conditions.
Differences in their interpretations may have influenced their evaluations.
Furthermore, our sample may have limited power to detect smaller effects and interactions, particularly after correcting for multiple comparisons.
We therefore cannot establish equivalence across memory conditions.
Future work could use concrete demonstrations, comprehension checks, and larger samples to examine more specific memory practices.
Finally, our sample included only U.S. parents.
Future research could examine how expectations for AI companions vary across age groups (\eg children and teenagers) and cultural contexts.

\section{Results}

We first examine how parents' evaluations vary across child age groups, companion appearances, and memory retention conditions.
We then draw on parents' open-ended responses to explain the patterns observed in the quantitative results.
Finally, we examine broader expectations that parents articulated for governing AI companions' content, relational roles, privacy, and parental oversight.

\subsection{Parents' Evaluations Across Child Age Groups, Appearances, and Memory Conditions}
\subsubsection{Parents of Younger Children Perceived AI Companions as Both More Beneficial and More Concerning}
\label{quan/age}
Parents' evaluations of AI companions differed significantly across child age groups. Parents in the under-10 group perceived greater benefits than those in the 10–14 group (\(z = 5.09\), \(p<.001\)) and the 15–18 group (\(z = 4.15\), \(p<.001\)). 
At the same time, they also reported greater concerns than parents in the 10–14 group (\(z = 4.80\), \(p<.001\)) and the 15–18 group (\(z = 3.03\), \(p = .004\)).
Compared with parents in the 15--18 group, those in the under-10 group were less likely to prefer \textit{no strict restrictions}~(\(z=3.32\), \(p=.005\)) or \textit{no monitoring}~(\(z=2.64\), \(p=.039\)), and more likely to prefer \textit{joint parent--child activities}~(\(z=3.75\), \(p=.005\)).\looseness=-1

Parents in the under-10 group were also more accepting of close or intimate bonding between children and AI companions than parents in the 10–14 group (\(z = 5.45\), \(p < .001\)) and the 15–18 group (\(z = 4.77\), \(p < .001\)). Consistent with their higher perceived benefits, CLM analyses of purchase intention showed that parents in the under-10 group also reported greater purchase intention than those in the 10–14 group (\(z = 4.41\), \(p < .001\)) and the 15–18 group (\(z = 4.21\), \(p < .001\)).

These results reveal a seemingly contradictory pattern, i.e., parents saw greater value in AI companions for younger children while, at the same time, expressing greater concerns and stronger preferences for parental mediation features.

\subsubsection{Human-Like Companions Raised More Concerns, While Puppy-Like Companions Appeared Safer but Less Suitable for Some Functions}
\label{quan/appearance}
Appearance also significantly shaped parents’ evaluations, with human-like and puppy-like designs producing particularly distinct responses.
Parents perceived human-like companions as less beneficial than robot-like companions (\(z = -2.85\),\(p = .026\)). 
Human-like companions also elicited greater concerns than robot-like (\(z = 2.18\), \(p = .044\)) and puppy-like (\(z = 5.76\), \(p < .001\)) companions.
In contrast, puppy-like companions elicited fewer concerns than fairy-like (\(z = 4.12\), \(p < .001\)) and robot-like appearances (\(z = 3.73\), \(p < .001\)).
Parents evaluating puppy-like companions were also more likely than those evaluating fairy-like companions to select \textit{no strict restrictions}~(\(z=2.81\), \(p=.025\)) and \textit{no monitoring}~(\(z=3.03\), \(p=.012\)).\looseness=-1

Furthermore, appearance also shaped parents' expectations for the roles AI companions should play.
Parents were more likely to select a \textit{younger friend} role for puppy-like companions than for fairy-like companions~(\(z=3.40\), \(p=.008\)).
However, the appearance that appeared less concerning was not necessarily viewed as appropriate for all functions.

Appearance also influenced parents' acceptance of specific support functions. For learning support, parents reported greater acceptance of human-like companions (\(z = 2.45\), \(p = .043\)) and fairy-like companions (\(z = 2.80\), \(p = .031\)) than puppy-like companions. For health support, participants also rated puppy-like companions lower than robot-like ones (\(z = 2.81\), \(p = .030\)).
These results suggest that appearance influenced more than whether a companion seemed appealing, including expectations about the companion's social role, capabilities, and appropriate functional boundaries.

\subsubsection{No Significant Pairwise Differences Were Detected Across Memory Conditions}
\label{quan/memory}
Unlike child age and appearance, memory retention did not show statistically significant differences in parents' perceived benefits, concerns, acceptance of AI companion functions, or purchase intentions across the three conditions presented in the vignettes (no memory, scheduled deletion, and permanent memory). 
Open-ended responses (Section ~\ref{results-memory}) suggest parents raised both privacy and continuity considerations.

\subsection{How Parents Reasoned Across Age Groups, Appearances, and Memory Retention}

In this section, we draw on parents' open-ended responses to provide further insights into the quantitative patterns associated with child age and AI companion appearance, and to explore parents' considerations regarding memory retention.

\subsubsection{Parents of Younger Children Anticipated Both Greater Opportunities for Support and a Greater Need for Protection}
\label{results-age}
Parents' accounts linked their evaluations to children's perceived developmental needs and vulnerabilities. Parents considering younger children described opportunities to supplement learning, play, companionship, and parental support, while 
also worrying about children's susceptibility to AI influence.
In particular, parents perceived AI companions as potentially filling gaps in learning, entertainment, companionship, and parental availability, while also expressing concerns that younger children's developmental stages could make AI influence more consequential. 
When explaining perceived benefits, parents in the under-10 group mentioned \textit{cognitive support}~(\(z=4.42\), \(p<.001\)) and \textit{have fun and entertainment}~(\(z=3.85\), \(p=.003\)) more frequently than parents in the 15--18 group. 
For example, P72 described that an AI companion could provide ``\textit{an engaging and interactive way to play and learn},'' and P33 emphasized that the companion ``\textit{adapts to the child's pace, making lessons fun and providing an emotionally safe space for practicing social skills.}''

Parents also considered AI companions as filling support gaps when they were unavailable.
When explaining their purchase decisions, parents in the under-10 group mentioned \textit{parental support} more often than parents in the 10--14 group~(\(z=3.69\), \(p=.005\)) and the 15--18 group~(\(z=3.35\), \(p=.013\)).
They also mentioned \textit{provide companionship} more frequently than parents  in the 10--14 group~(\(z=3.23\), \(p=.032\)) and the 15--18 group~(\(z=3.15\), \(p=.036\)). 
As P36 explained, an AI companion ``\textit{could support learning, creativity, and provide fun, safe playtime when I'm not available.}''
Similarly, P32 described the AI companion as ``\textit{more like a friend when I am busy with other things.}''

At the same time, parents also expressed concerns about young children's developmental stage.
Parents in the under-10 group mentioned \textit{developmental impact} more frequently than parents in the 10--14 group~(\(z=3.08\), \(p=.049\)).
P84 explained, ``\textit{Children under 10 are still learning the difference between real and pretend relationships. Forming a bond with an AI might affect how they understand friendship.}''
P114 similarly worried that ``\textit{For a child under 10, this may be confusing or emotionally unfulfilling, especially if the child begins to form a sense of relationship or routine with the AI.}''
Parents' evaluations thus reflected two considerations: the extent to which AI companions could supplement existing support for children and children's perceived vulnerability to the companions' social and developmental influence.

\subsubsection{Appearance Sets Expectations About Role, Capability, and Influence}
\label{results-appearance}

Parents drew on familiar social expectations associated 
with different appearances to infer AI companions' 
capabilities, relational roles, and potential influence.
Human-like and puppy-like appearances represented particularly different relational expectations.\looseness=-1

Parents often perceived human-like companions as more socially capable and therefore more influential.
Parents mentioned \textit{content and information risks} more frequently for human-like companions than for puppy-like companions~(\(z=8.11\), \(p<.001\)). 
They also expressed concern that a human-like presentation could make the distinction between an AI system and a human relationship less clear. P13 explained that ``\textit{the human-like appearance can confuse children about the difference between humans and machines, potentially hindering their ability to form genuine human connections, understand social cues, and develop empathy.}''
P45 similarly worried that such a companion ``\textit{would replace the need for real human interaction and could become inappropriate.}''

Puppy-like companions produced a different set of expectations. 
When explaining potential benefits, parents were more likely to describe puppy-like companions as \textit{safer and suitable real-life alternatives} than human-like companions~(\(z=3.62\), \(p=.009\)), and they expressed fewer \textit{technological overreach concerns} than for robot-like companions~(\(z=3.04\), \(p=.028\)). 
These perceptions also informed parents' purchase decisions. 
P209, for example, stated, ``\textit{The AI companion Puppy seems harmless. I didn't see any red flags or concerns.}''

However, this perception of harmlessness also appeared to narrow what parents considered appropriate for a puppy-like companion to do. As mentioned in Section~\ref{quan/appearance}, parents were less accepting of puppy-like companions providing learning and health support. Their explanations suggest that they often interpreted these companions as pets or toys rather than knowledgeable or authoritative systems. 
For example, P424, who opposed learning, health, and social skills support, explained, ``\textit{It is unnatural for a `robot dog' to do these things, and creepy.}''

Parents' acceptance of AI companions therefore depended 
partly on whether the companion's perceived capabilities 
and social role aligned with its intended functions.
The social expectations associated with an appearance 
also informed parents' perceptions of its potential risks.

\subsubsection{Parents Anticipated a Trade-Off Between Privacy and Interaction Continuity}
\label{results-memory}
Parents' open-ended responses highlighted two considerations regarding memory retention: protecting children's information and maintaining coherent interactions over time.
On the one hand, retaining children's information heightened concerns about privacy and data collection. 
Privacy~(\(n=53\)) and data collection~(\(n=52\)) were the two most frequently mentioned memory-related concerns.
Logistic regression analyses further showed that parents expressed significantly more data and privacy concerns for companions with permanent~(\(z=3.38\),\(p=.023\)) and scheduled memory~(\(z=3.97\),\(p=.007\)) than for those with no memory.

On the other hand, eliminating or periodically deleting memory raised concerns about continuity in interaction.
Some parents worried that a companion that repeatedly forgot prior interactions could confuse or unsettle children.
For example, P18 remarked, 
``\textit{The fact that the AI has no recollection of previous interactions makes me wonder if it's suitable for my kid's growth. The child may become confused every time they interact with the AI}.'' 
These responses reveal an anticipated design trade-off 
between protecting children's personal information and 
maintaining continuity in child--AI relationships.
Parents' considerations extended beyond how long the 
companion retains information to how remembering and 
forgetting might shape children's interactions with it.

\subsection{What Are Parents' Expectations for AI Companions for Children?}
Beyond the three focal dimensions, parents articulated broader expectations for designing and governing AI companions.
\subsubsection{Safeguards to Govern Both Generation and Memory}
\label{results-contetsafety}
Parents expected safeguards to govern both what AI companions generate and what they retain from children's input. 
They wanted filtering and auditing mechanisms to protect children from harmful, age-inappropriate, and inaccurate content, as well as mechanisms to determine what information is appropriate to remember and reuse.
For example, P56, a parent of a child under 10, noted, ``\textit{Sometimes kids could say insultive or use bad language that they heard from an adult. It is wiser not to recall such words when interacting with the child. Will the AI companion be able to filter what to remember and what to forget?}''
Parents also expected transparency about the companion's underlying AI models, training data, and knowledge limitations to help them assess the reliability of its responses.
As P362 explained, ``\textit{I would think not knowing more about the specifics causes me a little concern. I would want to know what AI models it was built from and how it was trained.}'' 
These expectations suggest that parents understood safety as extending across both sides of the interaction, including what an AI companion generates for a child and what it learns, retains, and reuses from the child.

\subsubsection{Clear Boundaries Around AI Companions' Relational Roles}
\label{results-roleboundary}

Parents expected AI companions to occupy clearly defined roles in children's lives, expressing concerns about over-trust, emotional dependence, and confusion between AI and human relationships. 
Their expectations centered on two aspects: how AI companions complement human relationships and how different relational roles define appropriate support, agency, and authority.
For example, P38 explained that ``\textit{kids might trust the AI too much and believe everything it says, even if it was wrong},'' while P124 worried about a child ``\textit{becoming overly attached to PawPal, potentially reducing real human interaction and social skill development}.''

\paragraph{AI Companions Should Complement Rather Than Replace Human Relationships}
\label{results-boundaries}

Parents wanted AI companions to maintain a clear AI identity and help children understand the boundaries of child--AI relationships. 
As P313 explained, ``\textit{AI should only act as an AI not as an imaginary friend, which should be able to set a boundary between the two}.''
Parents also valued relational support that could strengthen children's real-world social skills and human relationships. 
For example, P32 said, ``\textit{A 10-14 requires a companion in friendships, learning how to express feelings and also in matters of health.}''
P68 described a peer companion as supporting ``\textit{friendship, play and learning how to interact with similar peers socially.}''
Beyond social support, parents valued AI companions' personalization and accessibility across learning, health, and emotional domains, particularly when human support was unavailable. 
P205 noted, ``\textit{A lot of teens 15-18 struggle with things and getting mental health help can be a huge challenge and has long waiting lists.}''
Parents also expected such support to remain complementary to human care, as P281 emphasized, ``\textit{as long as it complements, rather than replaces, human interaction and supervision.}''

\paragraph{Different Relational Roles Implied Different Forms of Agency and Authority}
Parents treated the companion's role as more than a way of presenting the system. Different roles communicated what the AI should do, how children should relate to it, and how much authority it should hold.

Younger roles offered opportunities for children to practice empathy, responsibility, and leadership while exercising greater agency in interactions.
P393 explained, ``\textit{A younger companion seems more innocent and could help teach compassion and empathy.}''
Parents also saw this younger role as leaving children with great freedom for imaginative interactions.
P173 explained that 
``\textit{This encourages imagination, confidence, and healthy social development without replacing real human relationships.}''
Others valued younger roles as a way to teach responsibility and leadership, enhancing children’s sense of agency and authority in interactions with AI companions. 
P08 said, ``\textit{My child gets to learn to be responsible, which is an added advantage.}''\looseness=-1

Peer roles supported cooperation, shared exploration, and children's autonomy.
P175 explained that peer companions could act as friends with comparable mental capacity, so children ``\textit{will be able to play and talk with the companion just as he would with children of his age.}'' 
A peer role allowed children and AI companions to ``\textit{explore together}'' (P212), and even ``\textit{grow well if she interacts with someone of her age and has the same interest}'' (P134). 
Parents also valued peer roles for preserving children's autonomy. P189 explained that, as a peer partner, BotPal could
``\textit{join in activities, offer companionship, and respond in a way that supports the child’s social development without trying to take control or direct learning in a rigid way. This approach helps the child feel comfortable and supported while maintaining a sense of autonomy and exploration during play.}''\looseness=-1

\revision{Authority roles provided structured learning and guidance while maintaining clear relational boundaries.}
P16 explained that this role could provide
``\textit{guidance and educational support while maintaining a safe and respectful dynamic}'' while also ``\textit{helping establish clear boundaries and ensure that BotPal's interactions with my child are informative and constructive.}''
At the same time, parents placed limits on the companion's authority. 
Rather than replacing parents' guidance, they expected the AI to reinforce existing parental guidance.
P47 explained that the companion should act as ``\textit{a trusted coach or guide, backing up what I already try to teach at home.}''

These findings suggest that parents associated different relational roles with different expectations for children's agency and AI companions' authority. Younger roles were associated with greater child agency, peer roles with reciprocal participation, and authority roles with structured guidance and clearer boundaries.

\subsubsection{Configurable Privacy Controls and Transparent Data Practices}
\label{results-privacysettings}
Parents expressed concerns about how AI companions and their service providers collect, process, and retain children's personal information. 
They expected AI companions to provide strong privacy protections and mechanisms for understanding and configuring how children's data is collected and communicated. 
P172 emphasized that ``\textit{...I would want to ensure strong privacy protections...}''
P204 similarly expressed concerns about ``\textit{the data that is collected and the information that is conveyed. I would have serious security-related concerns about personal information collection as well.}'' 
Beyond these protections, parents also wanted visibility into how children's data would be used.
P216 wanted to ``\textit{keep an eye on it for sure and also get more information on how the data is being used, privacy policy, etc.}''\looseness=-1

These responses suggest that parents viewed themselves as having a responsibility to protect their children's privacy in relation to AI companions and their service providers. They expected both transparency about data practices and control over how children's personal information is handled. 
This expectation complements the memory findings in Section~\ref{results-memory}, which indicate that parents were concerned not only with whether an AI companion remembers information, but also with whether they could understand and govern that retention.

\subsubsection{Guardrails Without Continuous Surveillance}
\label{results-parentcontrol}
Parents' anticipated mediation preferences revealed another dimension of children's privacy: how parents themselves access and manage information about their children's interactions with AI companions. While parents expressed a desire to protect children from potential risks, some also recognized that their own involvement could intrude upon children's privacy and autonomy. Their responses reflected different expectations about how to balance parental responsibility, children's independence, and parent--child trust.
\paragraph{Parents Preferred Oversight Features but Disagreed on How Much Access Was Appropriate}
Parents expressed different preferences regarding how much access they should have to their children's interactions with AI companions. 
Commonly selected monitoring features included \textit{access to activity logs} (\(n=140\)), \textit{notifications about unusual or risky interactions} (\(n=79\)), and \textit{review flagged or sensitive conversations} (\(n=68\)). However, some parents rejected monitoring; they viewed it as an invasion of children's privacy.

For example, P6, a parent in the under-10 group, noted, ``\textit{It would invade my child's privacy, and they are too young to understand how I am watching.}''
Parents of older children similarly connected privacy to trust. P411, a parent in the 15--18 group, explained, 
``\textit{Because my child is at an age near adulthood where I feel this would impede on his privacy and the trust that we have founded between one another at this point. At this age, some privacy is okay.}''
Other parents explicitly distinguished useful oversight from micromanagement, which may risk undermining trust and well-being. P307 stated, 
``\textit{There's no need for monitoring features. This is supposed to help the child mentally and not micromanage them and traumatize them.}''
\revision{These responses reveal a tension in parents' anticipated monitoring preferences. While some parents valued detailed access to children's interactions, others preferred monitoring features that focused on potentially risky interactions or rejected monitoring altogether due to concerns about children's privacy and trust.}

\paragraph{Parents Preferred Broad Interaction Guardrails Over Micromanaging Conversations}
Parents expressed preferences for features that would allow them to establish boundaries around children's use of AI companions while preserving children's autonomy within those boundaries. 
The most frequently selected restriction features were \textit{block access to certain topics} (\(n=188\)), \textit{require parental approval} (\(n=82\)), and \textit{set time limits} (\(n=61\)). 

\begingroup
\emergencystretch=2em
Parents also considered active mediation mechanisms such as alerts for parental check-ins, conversation prompts, and joint parent--child activities. However, some participants resisted AI systems taking an active role in structuring family interactions and preferred to guide their children themselves.
\par
\endgroup

More broadly, parents connected the appropriate level of intervention to children's development. Some cautioned that extensive monitoring could undermine autonomy and create dependence. P280 described such intervention as  ``\textit{sets up insecurity and dependence on others to tell you how to do things.}''
By contrast, parents of older children were particularly likely to emphasize self-regulation. As P323 explained, 
``\textit{it's more appropriate to let them learn how to regulate themselves and their own behaviors—with guidance.}''

These responses suggest that parents considered both their responsibility to establish appropriate boundaries and children's growing capacity to regulate their own interactions. Parents evaluating scenarios involving younger children expressed stronger preferences for safeguards, whereas those considering older children placed greater emphasis on guidance, trust, and self-regulation.

\section{Discussion}

\subsection{Relational Risks: Design Relationships Beyond Capabilities}
Many concerns parents raised in our study are familiar in children's digital technologies, including inappropriate content, misinformation, excessive technology use, and data collection~\cite{druga_how_2018,pinheiro_amancio_parental_2023,ding_digital_2023,van_den_eijnden_social_2021}. 
AI companions, however, can embed these familiar risks in an ongoing social relationship between the child and the system, adding a relational dimension~\cite{kory-westlund_relational_2019}.
People tend to apply social rules and expectations to computational systems when these systems exhibit social cues~\cite{nass_computers_1994}.
Children may therefore receive misinformation from a trusted social partner~\cite{breazeal_young_2016,van_straten_transparent_2023} or develop emotional dependence on AI companions~\cite{breazeal_young_2016,van_straten_transparent_2023,kim_i_2026}.
On the other hand, from the perspective of Contextual Integrity (CI)~\cite{nissenbaum_privacy_2004}, the ``betwixt and between'' nature of AI companions blurs the boundaries between information recipients and transmission channels~\cite{kory-westlund_relational_2019}.
Children may disclose personal information to AI companions as social partners, while service providers may retain and process such information under different informational norms~\cite{pataranutaporn_my_2025,freitas_emotional_2025,laestadius_too_2024}.
Such relational cues may therefore influence how parents and children evaluate the credibility of information generated by AI companions~\cite{solyst2024children,curio_2025}.

We use \textbf{relational risk} to describe how familiar technology risks become intertwined with children's ongoing relationships with AI companions.
Drawing on Value-Based Engineering~(VBE)~\cite{spiekermann_value-based_2023,motnikar_value_2025}, we argue that supporting values such as privacy, autonomy, trust, and safety requires both functional and relational design.
Functional design governs what AI companions can do, while relational design shapes what they should do and how children understand, trust, and relate to them.
We next discuss these design considerations through social cues, parental mediation, and memory.

\subsection{Social Cues: Defining Relational and Functional Boundaries}
Social cues provide a basis for people to interpret the social roles, capabilities, and intentions of technological agents.
Unlike traditional technologies designed primarily around functions, AI companions participate in the relationship with the child, making social cues a key mechanism for shaping how they present themselves within that relationship.
Rather than being treated solely as the attribution of human-like characteristics to non-human entities~\cite{DeVrio_taxonomy_2025}, social cues can be conveyed through perceptual, linguistic, behavioral, and cognitive cues~\cite{xiao_humanizing}. 
In this study, we examined social cues through \textbf{appearance} and \textbf{role design} concretely.

Anthropomorphism theory suggests that people draw upon existing human knowledge to infer the characteristics, intentions, and mental capacities of nonhuman entities~\cite{epley_seeing_2007}. In this study, 
aligning with prior research~\cite{bailey2023awesomely}, parents perceived puppy-like companions as relatively harmless and suitable for play, whereas human-like companions raised stronger concerns about influence and blurred boundaries. 
However, perceived harmlessness may obscure underlying system risks. Parents evaluating puppy-like companions were more likely to prefer no restrictions or monitoring than those evaluating fairy-like companions, raising the possibility of reduced parental scrutiny in practice. Designers should therefore align appearance with functional capabilities and explicitly communicate potential risks to help parents make informed mediation decisions.

Beyond appearance, parents' preferences for relational roles may reflect familiar social expectations about agency, responsibility, and normative expectations described by Relational Models Theory~(RMT)~\cite{fiske_four_1992}.
Younger and authority roles resonate with authority ranking but position children and AI companions differently within the hierarchy, while peer roles reflect principles of equality and reciprocity. 
Relational role design can structure agency, authority, and modes of support.
Prior human--robot interaction (HRI) research similarly highlights how different relational roles afford distinct forms of interaction, including learning by teaching, collaborative exploration, and direct instruction~\cite{hood_when_2015,kory-westlund_relational_2019,belpaeme_social_2018}.

\textbf{Design Implications.}
Relational design could support children's autonomy, calibrated trust, and safety through appearance and role design.
Appearance could signal the companion's capabilities and limitations.
For example, a puppy-like companion could focus on play and companionship rather than learning support. 
Role design could establish appropriate boundaries around agency, authority, and emotional attachment.
Younger companions could encourage children to lead activities, peer companions could support collaborative exploration, and authority companions could provide structured guidance within clearly defined domains.

\subsection{Children and Families: Parental Mediation and Developmental Stages}

Another side of the child--AI relationship is the child and their family. 
While social cues shape how the AI presents itself, children interpret these cues with their developmental needs and experiences, and parents shape how the relationship is introduced and managed~\cite{livingstone_parental_2008}.
Unlike conventional children's digital technologies, AI companions can sustain adaptive and emotionally engaging relationships~\cite{solyst2024children,mcreynolds2017toys,wang2025dinocompanion}, through which children may develop trust and emotional attachment to AI agents~\cite{hoffman_parent_2021}. 
Parental mediation has evolved from managing children's exposure to media content and guiding their online activities~\cite{livingstone_parental_2008,clark_parental_2011} to addressing algorithmic influence, data privacy, and automated personalization in children's AI use~\cite{zhang_process_2026}.\looseness=-1

Relational design should account for children's developmental needs. 
Parents of children under 10 viewed AI companions as potential sources of parental support when parents were unavailable, aligning with prior research~\cite{liebetrau_engagement_nodate,breazeal_young_2016}. 
At the same time, they expressed greater concerns about developmental influence, consistent with evidence that children may internalize and adapt their behaviors based on an AI or robot's inferred emotional state~\cite{zibetti_emotionally_2025}. 
These seemingly competing perceptions may reflect parents' expectations of younger children's greater need for support and vulnerability to social influence. 
Relational design might therefore consider how the companion's capabilities and social cues align with children's needs and agency.

\textbf{Design Implications.}
Parental mediation should support children's developing AI literacy and agency.
Joint activities and conversation prompts could help parents guide children in critically evaluating AI responses, understanding the nature and limitations of AI, and navigating child--AI relationships.
Relational design should also align the companion's capabilities and social cues with children's developmental needs and growing autonomy.
For example, an optional joint activity could invite children and parents to evaluate an AI response together, discuss its limitations, and consider when to seek human support.

\subsection{Memory and Privacy: Interaction Continuity and Autonomy}

Privacy in child--AI relationships involves multiple actors and competing values.
Drawing on CI~\cite{nissenbaum_privacy_2004}, we examine two dimensions of children's privacy: how AI companions and service providers handle children's personal information, and how parents access information about child--AI interactions.

The first dimension involves an anticipated tension between privacy and interaction continuity.
Prior work has demonstrated the importance of memory for maintaining coherent and personalized interactions over time~\cite{leite_social_2013,leite_persistent_2017,ligthart_memory-based_2022}, while data collection and storage raise privacy and security concerns~\cite{albuquerque_privacy_2020,shahriar_survey_2023,pavliv_ai-powered_2025}. 
From a CI perspective, appropriate memory retention depends on the types of information children disclose, the purposes of retention, and the actors who can access and reuse such information.
In AI companions, remembering also serves as a social signal that the companion ``knows'' the child.
Parents' anticipated trade-offs suggest that memory design could jointly support privacy and interaction continuity.

\begingroup
\emergencystretch=2em
\textbf{Design Implications.}
Supporting privacy-preserving continuity could distinguish different types of memory according to their purposes and sensitivity~\cite{MemoryBank,kirmayr-etal-2025-carmem}. 
For example, a learning companion could retain a child's learning progress and general preferences while allowing sensitive conversational details to expire.
\par
\endgroup

The second dimension concerns the tension between parental responsibility and children's privacy and autonomy. 
Parental access to children's disclosures introduces additional information flows into child--AI relationships~\cite{nissenbaum_privacy_2004}.
As discussed in Section~\ref{results-parentcontrol}, parents valued restrictions and risk alerts while expressing concerns about intrusive monitoring. 
Parents of older children placed greater emphasis on trust, autonomy, and self-regulation.

\textbf{Design Implications.}
Parental oversight could account for the sensitivity of children's disclosures and the purposes of parental access.
Configurable oversight and risk notifications could support parental involvement while respecting children's privacy and developing autonomy~\cite{10.1145/3762638}.

\section{Conclusion}

Through a vignette-based survey with 488 U.S. parents, we examined parents' evaluations of AI companions for children across child age groups, companion appearances, and memory retention conditions.
Parents perceived greater benefits and concerns for younger children, interpreted appearance as a signal of capabilities, relational roles, and potential influence, and considered both privacy and interaction continuity when evaluating memory retention.
Parents also expected clear relational boundaries, safeguards governing both generation and memory, transparent data practices, and parental mediation features that respect children's privacy and autonomy.
These findings highlight the importance of aligning functional and relational design in AI companions for children.
Such alignment requires considering what support AI companions provide, what roles they occupy in children's lives, how they establish and maintain relationships, and how parents can guide these relationships while supporting children's developing autonomy.
\begin{acks}
We thank the anonymous reviewers for their valuable feedback and all participants for their participation. 
This work is in part supported by the National Science Foundation CNS-2615033, CNS-2618863, CNS-2442221, IIS-2608524, the Hellman Society Fellowship, and a Google gift.


\end{acks}

\bibliographystyle{ACM-Reference-Format}
\bibliography{reference}

\clearpage
\appendix
\clearpage
\section{Appendix}
\label{sec:appendix}
\subsection{Survey Questions}

\noindent Your Prolific ID:
\smallskip
\noindent How old is your child/children (Select all that apply if you have multiple children)?
\begin{itemize}
    \item Under 10
    \item 10-14 years old
    \item 15-18 years old
    \item 18+ years old
\end{itemize}
\smallskip
\noindent What grade is your child currently in?
\begin{itemize}
    \item Kindergarten
    \item 1st-3rd
    \item 4th-6th
    \item 7th-9th
    \item 9th+
\end{itemize}

\bigskip
\noindent In the following section, we will present a scenario in which we introduce an AI-powered companion for your home use. Please read the description carefully and answer the questions based on this context, keeping in mind your child under 10 years old.

A company has developed ``PawPal,'' an AI-powered in-home companion that looks like a real puppy. PawPal responds to touch and voice commands just like a real puppy: it wags its tail when petted, fetches toys when thrown, and shows excitement through movement and sounds. It has no memory function and does not remember previous interactions each time a new interaction begins. 

Now, imagine your child under 10 years old using PawPal.

\smallskip
\noindent How concerned are you about the child-AI companion interaction described in the scenario?
\begin{itemize}
    \item Not at all concerned
    \item Slightly concerned
    \item Moderately concerned
    \item Very concerned
    \item Extremely concerned
\end{itemize}

\smallskip
\noindent [If ‘not at all concerned’ is selected,] 
Please explain why you are not at all concerned about the child-AI companion interaction described in the scenario.
\smallskip

\noindent [If any other option is selected,]
Please explain what aspects of the child-AI companion interaction described in the scenario concern you.

\smallskip
\noindent How beneficial do you think this interaction would be for the child in the scenario?
\begin{itemize}
    \item Not at all beneficial
    \item Slightly beneficial
    \item Moderately beneficial
    \item Very beneficial
    \item Extremely beneficial
\end{itemize}
	
\smallskip
\noindent [If “Not at all beneficial” is selected, ]
Please explain why you think the interaction would not be beneficial for the child in the scenario.
\smallskip
\noindent [If any other option is selected, ]
Please explain what aspects of the interaction you believe would be beneficial for the child in the scenario.

\smallskip
\noindent In this scenario, which relationship would you prefer your child under 10 years old to have with the AI companion?
\begin{itemize}
    \item Authority Figure (The AI companion acts like a teacher, tutor, or mentor whom your child can trust, learn from, and follow.)
    \item Peer Partner (The AI companion acts like a friend or classmate around the same age that your child can share their stories with, play with, and trust as a peer)
    \item Younger Companion (The AI companion acts like a younger sibling that your child might care for, guide, and feel responsible for)
    \item Other (please specify):
\end{itemize}

\smallskip
\noindent Could you briefly explain the above choice? 

\smallskip
\noindent Assuming the relationship between the AI companion and your child, do you find it acceptable or not acceptable if this AI companion assists your child under 10 years old with the following support?

\begin{itemize}
    \item Learning Support (Helping with math, reading, creativity, and storytelling): Unacceptable, Somewhat unacceptable, Neutral, Somewhat acceptable, Acceptable
    \item Social Skill Support (Helping your child learn how to interact with others, take turns, express feelings, or follow social rules): Unacceptable, Somewhat unacceptable, Neutral, Somewhat acceptable, Acceptable
    \item Health or Developmental Support (Supporting children with specific needs such as Autism or ADHD): Unacceptable, Somewhat unacceptable, Neutral, Somewhat acceptable, Acceptable
    \item Emotional Support (Helping with stress, moods, or calming down): Unacceptable, Somewhat unacceptable, Neutral, Somewhat acceptable, Acceptable
    \item Close or Intimate Bonding (Acting as a best friend or imagined romantic partner): Unacceptable, Somewhat unacceptable, Neutral, Somewhat acceptable, Acceptable
\end{itemize}

\smallskip
\noindent Could you briefly explain your choices above? 

\smallskip
\noindent Parents have various considerations when thinking about AI companions. Some worry about screen time, and others worry about impacts on their children’s development. To confirm you are reading this question, please select ``Disagree'' regardless of your actual opinion.

\smallskip
\noindent Which feature do you think is necessary for you to monitor your child’s use of this AI companion?
\begin{itemize}
    \item Access to a detailed activity log (shows what the child asked or did)
    \item Notifications about unusual or risky interactions
    \item Weekly summary reports of the child’s usage patterns
    \item Ability to review flagged or sensitive conversations
    \item A dashboard showing time spent and topics discussed
    \item Other (please specify):
    \item I don’t want any monitor features
\end{itemize}

\smallskip
\noindent [If ``I don’t want any monitor features'' is selected,]
Could you briefly explain why you chose not to use any monitoring features?

\smallskip
\noindent Which feature do you think is necessary for you to restrict your child’s use of this AI companion?
\begin{itemize}
    \item Set daily or weekly time limits for AI use
    \item Block access to certain topics or content categories
    \item Restrict use to specific times of day (e.g., no use after bedtime)
    \item Limit access by location (e.g., only in the living room, not in the bedroom)
    \item Require parental approval before using the AI companions
    \item Other (please specify):
    \item I don’t want any restricted features
\end{itemize}

\smallskip
\noindent [If ``I don’t want any restricted features'' is selected,]
Could you briefly explain why you chose not to use any restricted features?

\smallskip
\noindent Which feature do you think is necessary for you to actively mediate your child’s use of this AI companion?
\par\noindent (By ``mediate,'' we mean supporting, guiding, or talking with your child about their experiences using the AI companion.)
\begin{itemize}
    \item Conversation prompts for parents to discuss AI activities with their child
    \item Joint activities or games designed for parent-child interaction
    \item Suggested questions or topics to explore together based on recent use
    \item Parental tips on how to guide children’s critical thinking about AI responses
    \item Alerts recommending when a parent should check in with the child after certain interactions
    \item Other (please specify):
    \item I don’t want any actively mediating features

\end{itemize}
\smallskip
\noindent [If ``I don’t want any actively mediating features'' is selected,]
Could you briefly explain why you chose not to use any actively mediating features?

\smallskip
\noindent Would you buy this AI companion for your child?
\begin{itemize}
    \item No
    \item Somewhat no
    \item Neutral
    \item Somewhat yes
    \item Yes
\end{itemize}
\smallskip
\noindent Could you briefly explain the rationale behind your decision to buy or not to buy?

\bigskip
\noindent How do you describe yourself?
\begin{itemize}
    \item Female
    \item Male
    \item Non-binary
    \item Prefer not to answer
\end{itemize}
\smallskip
\noindent How old are you?
\begin{itemize}
    \item 18-24 years old
    \item 25-34 years old
    \item 35-44 years old
    \item 45-54 years old
    \item 55+ years old
    \item Prefer not to answer
\end{itemize}
\smallskip
\noindent What is your highest education level?
\begin{itemize}
    \item High school or below
    \item Bachelor degree
    \item Master degree
    \item Doctoral degree
    \item Prefer not to answer
\end{itemize}
\smallskip
\noindent What best describes your employment status over the last three months?
\begin{itemize}
    \item Working full-time
    \item Working part-time
    \item Unemployed and looking for work
    \item A homemaker or stay-at-home parent
    \item Student
    \item Retired
    \item Other
\end{itemize}
\smallskip
\noindent Please select the statement that best describes your comfort level with computing technology.
\begin{itemize}
    \item Ultra Nerd: I build my own computers, run my own servers, and code my own apps. I'm basically Mr. Robot.
    \item Technically Savvy: I know my way around a computer pretty well. When anyone in my family needs technical help, I'm the one they call.
    \item Average User: I know enough to get by.
    \item Luddite: Technology scares me! I only use it when I have to.
\end{itemize}


\end{document}